\documentclass[aps,reprint,prd,twocolumn,groupedaddress]{revtex4-2}

\usepackage{amsmath}
\usepackage{amsfonts}

\renewcommand{\Re}{\operatorname{Re}}

\usepackage{combelow}
\usepackage{hyperref}
\usepackage{comment}

\usepackage{graphicx}

\begin{document}

\title{How Many Anti-Branes Fit in a Klebanov-Strassler Throat?}

\author{Severin L\"ust}
\email{severin@lpthe.jussieu.fr}
\affiliation{Sorbonne Universit\'e, CNRS, Laboratoire de Physique Th\'eorique et Hautes \'Energies, LPTHE, F-75005 Paris, France}

\date{December 15, 2026}

\begin{abstract}
    We numerically construct fully backreacted solutions for anti-D3 branes smeared over the tip of the Klebanov-Strassler throat. We find that these solutions exist only if the number of antibranes does not exceed $g_s M^2 / 93$, where $g_s$ is the string coupling and $M$ the RR three-form flux. This bound severely constrains KKLT-like de Sitter vacua in type IIB orientifold compactifications. We also find a discrete ladder of regular non-supersymmetric solutions with Klebanov-Strassler asymptotics. Each gives rise to a distinct family of antibrane solutions subject to an analogous bound.
\end{abstract}

\maketitle

\section{Introduction}

Quantum gravity is hard to test experimentally.
An important observational constraint comes from the accelerated expansion of the universe, suggesting a positive vacuum energy.
Whether string theory admits such cosmologies is therefore a central question and remains open even in the simplest case of a de Sitter vacuum.

One of the best-studied proposals for string theory de Sitter vacua is the KKLT scenario \cite{Kachru:2003aw}.
It attempts to obtain a positive vacuum energy by embedding supersymmetry-breaking anti-D3 branes in the strongly warped part of a Calabi-Yau orientifold compactification.
This geometry is locally modeled by the Klebanov-Strassler (KS) solution \cite{Klebanov:2000hb}.

The consistency of anti-branes in the KS throat has been debated extensively.
Treated as probes, they
are metastable as long as their number is small compared with the flux in the throat \cite{Kachru:2002gs}.
Their backreaction, however, may lead to singular fluxes at the tip \cite{Bena:2009xk, Dymarsky:2011pm, Bena:2011hz, Bena:2011wh, Bena:2012bk, Bena:2012vz, Gautason:2013zw}, whose physical interpretation remains unclear \cite{Bena:2014jaa, Michel:2014lva, Cohen-Maldonado:2015ssa, Armas:2018rsy, Blaback:2019ucp, Nguyen:2021srl}.

It was further argued in \cite{Bena:2018fqc} (see also \cite{Blumenhagen:2019qcg, Bena:2019sxm, Dudas:2019pls, Randall:2019ent}) that $N_{\overline{\mathrm{D3}}}$ anti-branes destabilize the 
geometry
unless
\begin{equation}\label{eq:gsM2bound}
    g_s M^2 \geq c \, N_{\overline{\mathrm{D3}}} \,,
\end{equation}
for $c \approx 46$, where $g_s$ is the string coupling and $M$ denotes the number of RR three-form flux quanta in the throat.

While $g_s$ and $M$ can be chosen freely in a non-compact holographic setup, moduli stabilization and tadpole cancellation constrain them in a compactification, making \eqref{eq:gsM2bound} difficult to satisfy (see, e.g., \cite{Bena:2020xrh}).
Moreover, it was found in \cite{Carta:2019rhx, Gao:2020xqh} that control over the bulk of the compactification 
is in tension with such a bound.

However, the validity of the four-dimensional off-shell potential \cite{Douglas:2007tu,Douglas:2008jx} underlying \eqref{eq:gsM2bound} has been questioned \cite{Lust:2022xoq}.

We therefore numerically construct fully backreacted solutions of ten-dimensional type IIB supergravity for anti-D3 branes smeared over the tip of the KS throat.
These solutions 
exist only up to a maximal number of anti-branes, confirming a bound of the form \eqref{eq:gsM2bound} with $c \approx 93$.
We also find a discrete series of smooth non-supersymmetric solutions without anti-branes.

\section{Setup}

To find smeared antibrane solutions we follow \cite{Bena:2009xk} and work within the Papadopoulos and Tseytlin (PT) ansatz \cite{Papadopoulos:2000gj}, a consistent truncation of type IIB supergravity on the conifold, realizing the $SU(2) \times SU(2) \times \mathbb{Z}_2$ symmetry of the KS solution.

The ansatz for the ten-dimensional metric reads
\begin{equation}
\begin{split}\label{eq:metricansatz}
P^{-1} ds_{10}^2 ={}& e^{2A+2p-x}\,\eta_{\mu\nu}\,dx^\mu dx^\nu
+ e^{-6p-x}\left(d\tau^2 + g_5^2\right)\\
&+ e^{x+y}\left(g_1^2+g_2^2\right) + e^{x-y}\left(g_3^2+g_4^2\right) \,,
\end{split}
\end{equation}
where $g_1, \dots, g_5$ denote a basis of one-forms on $T^{1,1}\simeq S^2\times S^3$ \cite{Klebanov:2000hb}, the base of the conifold.
At the tip of the KS solution, the two-sphere spanned by $g_1,g_2$ shrinks, while the three-sphere spanned by $g_3,g_4,g_5$ stays finite.

The fluxes are
\begin{equation}\begin{aligned}\label{eq:fluxansatz}
P^{-1} B_2 &= f\,g_1\wedge g_2+k\,g_3\wedge g_4 \,, \\
P^{-1} F_3 &= F\,g_1\wedge g_2\wedge g_5+(2 -F)\,g_3 \wedge g_4\wedge g_5 \\
&\qquad +\dot F\,d\tau\wedge(g_1\wedge g_3+g_2\wedge g_4) \,,\\
P^{-2} F_5 &=(1+\star)\, K\,g_1\wedge g_2\wedge g_3\wedge g_4\wedge g_5 \,,
\end{aligned}
\end{equation}
with $K=f\,(F-2)- k\,F$ fixed by the Bianchi identity $d F_5 = H_3 \wedge F_3$, and $\dot{} = \frac{d}{d\tau}$.
Up to exact terms, $F_3=2 P g_3\wedge g_4\wedge g_5$.
Therefore, 
\begin{equation}
    P=\tfrac14\sqrt{g_s}M\alpha' \,,
\end{equation}
where $M\in\mathbb{Z}$ is the $F_3$ flux through the $S^3$.
We used the $\mathrm{SL}(2,\mathbb{R})$ symmetry of type IIB supergravity to absorb $\sqrt{g_s}$ into $P$, so that the dilaton $\Phi \rightarrow 0$ asymptotically.
The three-form fluxes induce a running D3 charge
\begin{equation}\label{eq:D3charge}
    N(\tau)=\frac{1}{(2\pi)^4\alpha'^2}\int_{T^{1,1}}F_5=\frac{g_sM^2}{4\pi}\,K(\tau) \,,
\end{equation}
where $N(0) \neq 0$ signals (anti-)branes localized at the tip.

The functions $\phi^a=(x,\,y,\,p,\,A,\,f,\,k,\,F,\,\Phi)$ depend only on $\tau$.
Their equations of motion are second-order ordinary differential equations, subject to a zero-energy constraint, and follow from a one-dimensional action given in Appendix~\ref{app:PT}.

In the non-compact (holographic) setup, the radial coordinate takes values $\tau \geq 0$, where $\tau = 0$ is the infrared (IR) end of the geometry and $\tau \to \infty$ its ultraviolet (UV).

In practice, we impose UV boundary conditions at a finite cutoff $\tau=T$.
When the warped throat is embedded into a Calabi-Yau orientifold along the lines of GKP \cite{Giddings:2001yu} and KKLT \cite{Kachru:2003aw}, one may think of this cutoff as the region where the throat joins the bulk of the compactification.

\subsection{UV boundary conditions}

In the asymptotic UV, the KS solution approaches the Klebanov-Tseytlin (KT) solution \cite{Klebanov:2000nc}.
The KT solution depends on one free parameter $\tau_1$ and has a running D3 charge \eqref{eq:D3charge}, $N(\tau)=\frac{g_sM^2}{2\pi}\,(\tau-\tau_1)$.
Solutions with different $\tau_1$ can be matched by shifting $T$.
Therefore, $\tau_1$ parametrizes the length of the throat.

To state the UV boundary 
conditions, we linearize the equations of motion around the KT solution.
This yields 7 normalizable modes,
corresponding to vacuum expectation values of the holographically dual operators, and 7 non-normalizable modes, corresponding to their sources (see, e.g., \cite{Bena:2009xk,Bena:2011wh, Baumann:2008kq}). 
We set all sources to zero and thus impose
\begin{equation}\label{eq:KTbc}
    \phi^a(T)=\phi^a_{\rm KT}(T-\tau_1)+\sum_{i=1}^{7}c^i\,\delta\phi^a_i(T) \,,
\end{equation}
and analogously for the derivatives $\dot \phi^a(T)$,
where the sum runs over all normalizable modes.
Together with $\tau_1$, the $c^i$ constitute 8 free constants of integration.

\subsection{IR boundary conditions}

In the IR, we impose boundary conditions describing the near-brane behavior of (anti-)D3-branes smeared over the $S^3$, following \cite{Bena:2012bk, Bena:2012vz}.
These boundary conditions depend on seven free constants of integration as well as an additional parameter $n=K(0)$.
By \eqref{eq:D3charge}, the latter determines the number of branes at the tip, $N_\mathrm{D3}=N(0)=n g_sM^2/(4\pi)$.

For $n>0$, these are D3-branes, which preserve the supersymmetries of KS, and the full solution follows from KS by the constant shift $f\to f_\mathrm{KS}-\tfrac{n}{2}$, $k\to k_\mathrm{KS}-\tfrac{n}{2}$, with the warp factor re-evaluated for the shifted $K=K_\mathrm{KS}+n$.

For anti-D3-branes, $n<0$, this shift would induce a negative warp factor at small $\tau$, and one needs a genuinely non-supersymmetric solution.
It was observed in \cite{Bena:2009xk,Bena:2012bk} that this leads to $\left.f-k \right|_{\tau = 0} \neq 0$ and hence to singular three-form fluxes.
Here, we take this potentially unphysical singularity at face value and accept it in our solutions.

For $n=0$, we consider solutions with a regular tip, requiring a smooth geometry with finite-size $S^3$ and shrinking $S^2$, regular fluxes and a finite dilaton.
This corresponds to a separate set of boundary conditions, also involving seven free constants of integration.

The detailed UV and IR boundary conditions are given in Appendices~\ref{app:KT} and~\ref{app:IR}, respectively.

\section{Numerical solutions}

We construct the solutions of the boundary value problem numerically.
The IR and UV constants of integration are determined by matching solutions obtained from the two ends.
Since perturbations grow or decay exponentially along the throat, integrating
from one end to the other
is numerically unstable.
We therefore use multiple shooting, matching $\phi^a$ and $\dot\phi^a$ at the junctions between several shorter intervals.

At fixed $n$, the total number of constants of integration matches the number of conditions.
Consequently, solutions with a regular tip are isolated, while those with the anti-brane tip form one-parameter families.

Since $P$ drops out of the equations of motion and boundary conditions, the solutions depend only on
\begin{equation}\label{eq:nu}
    \nu = \frac{\left|N_\mathrm{D3}\right|}{g_s M^2} = \frac{\left|n\right|}{4\pi} \,,
\end{equation}
in terms of which we quote all results below.

\begin{figure}[hbt]
\includegraphics[width=0.495\columnwidth]{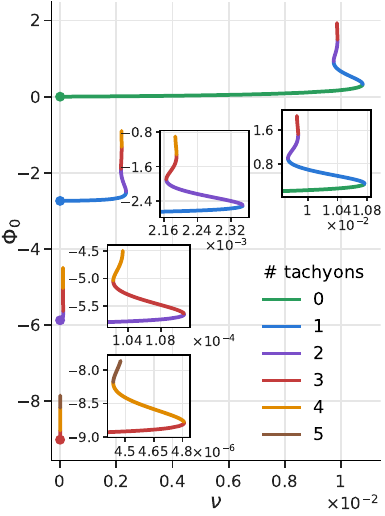}
\hspace{-0.12cm}
\includegraphics[width=0.495\columnwidth]{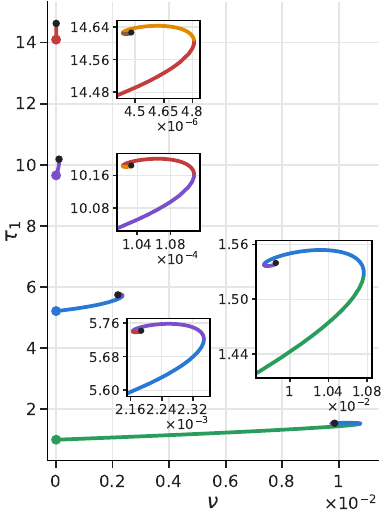}
\caption{\label{fig:families}
Tip value $\Phi_0$ of the dilaton (left) and KT parameter $\tau_1$ (right) against $\nu$ in eq.~\eqref{eq:nu}.
Colored dots at $\nu = 0$: KS and $\mathrm{KS}_k$, $k=1,2,3$.
Lines: anti-brane families, colored by the number of tachyonic directions.
Black dots: singular tip solutions, endpoints of the families (not shown on the left).
}
\end{figure}

For $n \geq 0$, our method reproduces the known exact solutions.
Fig.~\ref{fig:families} summarizes our results for $n\leq0$.

\subsection{Anti-branes on KS}

For $n < 0$, we find a family of anti-brane solutions that approaches KS as $\nu\to0$.
For small $|\nu|$ the deviation from KS is linear in $\nu$, and the solutions agree with those found analytically in \cite{Bena:2009xk,Bena:2011wh}.

As $\nu$ increases, the solutions are not captured anymore by the linear approximation of \cite{Bena:2009xk,Bena:2011wh}.
Moreover, at
\begin{equation}\label{eq:Nc}
    \nu_c  =0.010766
\end{equation}
the family merges with a second, tachyonic branch.
For $|\nu|$ larger than this critical value no solution connected to KS exists, so the number of anti-branes in the KS throat is bounded by $g_s M^2 \gtrsim 93\, N_{\overline{\mathrm{D3}}}$.

\subsection{Spiral and singular tip}

Following the second branch further, $|\nu|$ decreases until $\nu=0.009731$, where this branch merges with a third branch
with two tachyonic directions.
This behavior repeats, and $\nu$ oscillates  with decreasing amplitude around $\nu_*=0.009853$.
At each turning point one more mode becomes tachyonic.

Further along the family, 
the tip value $\Phi_0$ of the dilaton grows without bound.
The family approaches a limiting solution with a singular tip, where the dilaton diverges as
$\Phi\sim-\tfrac15\log\tau$.
We construct this solution and determine $\nu_*$ directly by imposing suitable singular IR boundary conditions (see App.~\ref{app:IR}).

\subsection{Excited KS solutions and their anti-branes}

We also find a discrete series of smooth solutions with a regular tip in the IR and KT boundary conditions \eqref{eq:KTbc} in the UV.
We denote these solutions by $\mathrm{KS}_k$.
They are non-supersymmetric and have $k$ tachyonic directions.
At equal UV data, their tip moves deeper into the IR, with $\tau_1 = 5.21$, $9.65$, and $14.09$ for $k=1,2,3$, compared with $\tau_1=1$ for the supersymmetric KS solution.

In contrast to KS, the dilaton of $\mathrm{KS}_k$ runs along the throat and decreases towards the tip,
approximately as $\Phi_0 \to \Phi_0 - \pi $ for $k \to k + 1$.

Each of these solutions is the starting point of a family of anti-brane solutions 
that exists up to a maximal charge and shows the same spiraling behavior as on KS.
Its first branch 
inherits the $k$ tachyonic directions of $\mathrm{KS}_k$.

For example, on $\mathrm{KS}_1$ the 
maximal charge is $\nu_c=0.002349$, so the bound becomes $g_s M^2\gtrsim 426\,|N_\mathrm{D3}|$, while the limiting singular solution sits at $\nu_*=0.002187$.

\subsection{Stability and energy}

Following \cite{Berg:2005pd,Berg:2006xy}, we numerically compute the scalar fluctuation spectrum within the PT ansatz on each branch.
This yields the tachyon counts
quoted above and shown in Fig.~\ref{fig:families}.
The increase of the number of tachyons $n_\mathrm{t}$ at each turning point is consistent with conservation of the total index $\sum(-1)^{n_\mathrm{t}}$ over all solutions at fixed $\nu$ (see \cite{Lust:2024aeg} for a related discussion).

As $\nu\to0$, the scalar spectrum  
approaches that of the corresponding regular solution (see \cite{Berg:2006xy} for KS), with no parametric separation between the lightest modes and the rest of the tower.
Moreover, the mode that becomes massless at $\nu_c$ has little overlap with the lightest modes at small $\nu$.
This suggests that a 4d EFT of the lightest modes may not reliably capture the bound \eqref{eq:gsM2bound}.

The energy of each solution can be obtained from the on-shell value of the action (see App.~\ref{app:PT}).
For $\nu\to0$ it reproduces the energy of $|N_\mathrm{D3}|$ probe anti-branes at the tip of KS.
Backreaction lowers it to $\approx80\%$ of the probe value at $\nu = \nu_c$.

Appendix~\ref{app:spectrum} gives details of both calculations.

\section{self-similarity of the solutions}

Part of the structure of the families of
solutions can be understood analytically.

\subsection{Excited KS solutions}

To explain the infinite family of excited KS-like solutions, we consider the following exact solution \cite{Gubser:2001eg}
\begin{equation}\label{eq:cone}
\begin{gathered}
    x=\tfrac{\sqrt2}{4}\,\tau \,,\quad p=-\tfrac{\sqrt2}{12}\,\tau \,,\quad A=\tfrac{\sqrt2}{3}\,\tau \,,\quad \Phi=\tfrac{\sqrt2}{2}\,\tau \,,\\
    y=0 \,,\qquad f=k=0 \,,\qquad F=1 \,.
\end{gathered}
\end{equation}
The corresponding ten-dimensional metric takes the form of a singular cone, $F_3$ is constant, and $B_2=F_5 = 0$.
The solution is invariant under radial translations $\tau \to \tau + c$ combined with an exact scaling symmetry of the equations of motion (eq.~\eqref{eq:scaling} with $\lambda=c/(2\sqrt2)$).

The excited solutions consist of three regions:
a smooth KS-like tip region, an intermediate region close to \eqref{eq:cone}, and a KT region in the UV.
Since the full solution has $y\neq0$ and non-vanishing fluxes $H_3$ and $F_5$, the intermediate region must be a deformation of \eqref{eq:cone}.
Of its 15 linear deformation modes $\delta \phi^a \sim e^{\lambda \tau}$, one pair is oscillatory,
\begin{equation}
    \delta y = \delta F \propto e^{(-1\pm i)\,\tau/\sqrt2} \,.
\end{equation}
Consequently, a solution that matches the IR and UV regions continues to do so, up to small corrections, when the intermediate region is prolonged by 
a half-period,
$\Delta \tau = \pi\sqrt2 \approx 4.44 $.
Correspondingly, the KT parameter $\tau_1$ increases by the same amount, 
in agreement with the numerical solutions.

Accordingly, up to small corrections, the tip region of KS$_{k+1}$ is the image of that of KS$_k$ under the scaling symmetry with $c=-\pi\sqrt2$.
At fixed UV data, the solutions converge to a singular solution consisting of \eqref{eq:cone}
in the IR
and KT in the UV.

The solution \eqref{eq:cone} was found in \cite{Gubser:2001eg}, together with a similar discrete family of regular solutions with Maldacena-N\'u\~nez \cite{Maldacena:2000yy} asymptotics.
To our knowledge, the solutions with KT asymptotics have not appeared before.

\subsection{Anti-D3 spirals}

The spirals of anti-D3 solutions originate from a similar mechanism.
Sufficiently far along each family, the solutions again consist of three regions.
From the tip up to $\tau\approx\epsilon$, they have the form of smeared anti-D3 branes.
An intermediate region, where the solutions are small deformations of the limiting singular solution at the center of the spiral, connects this tip region to an outer region extending into the KT regime.

Along the spiral, $\epsilon$ decreases until the intermediate region extends all the way to the tip at $\epsilon=0$.
Since the corresponding singular IR boundary conditions have one free parameter less than the anti-D3 boundary conditions, the resulting singular solution only exists for a discrete charge $\nu= \nu_*$.

\begin{figure}[hbt]
    \centering
    \includegraphics[width=0.9\linewidth]{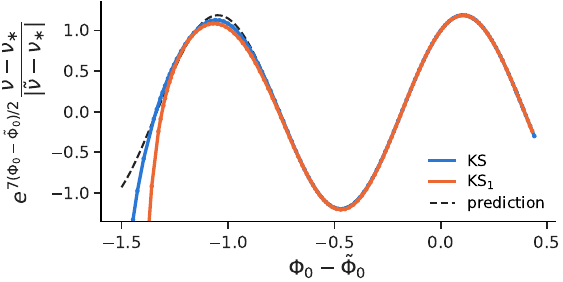}\hspace{0.7cm}
    \caption{Comparison of the numerical antibrane solutions on KS and KS$_1$ with the analytical prediction (dashed) for damping and frequency of the oscillation of the antibrane charge $\nu$ around the singular solutions at $\nu = \nu_*$.
    Amplitude and phase are fixed by the third turning point $(\tilde\Phi_0,\tilde\nu)$ of $\nu$.}
    \label{fig:oscillation}
\end{figure}

The intermediate region plays a similar role as \eqref{eq:cone} for the KS$_k$ family.
At small $\tau$, its linear deformations behave as $\delta \phi^a \propto \tau^{\lambda}$.
Again, one pair is oscillatory, $\lambda = (-7\pm i\sqrt{119})/10$.
The anti-D3 tip
excites this pair, and the full solution only exists if it carries the charge
\begin{equation}
    \nu-\nu_* \propto \epsilon^{7/10}\cos\!\big(\tfrac{\sqrt{119}}{10}\log\epsilon+ \mathrm{const.}\big) \,.
\end{equation}
Each half-period of the cosine adds a branch of solutions, and $|\nu - \nu_*|$ decreases by $e^{-7\pi/\sqrt{119}}=0.133$ from one turning point to the next, compared with the measured values $0.1328$ (KS) and $0.1337$ (KS$_1$), see Fig.~\ref{fig:oscillation}.

For the anti-D3 solutions on KS$_k$, the outer region also contains the cone region of KS$_k$.
Since the spiral is produced near the tip, its shape
is the same for all $k$.
The tip regions 
of successive KS$_k$
are related by the same scaling symmetry as above, which maps $\nu\to e^{-\pi}\nu$.
All charges along the anti-D3 family, such as $\nu_*$ and all turning points, are therefore reduced by $e^{-\pi}=0.043$ from KS$_k$ to KS$_{k+1}$ for $k \gg 1$ (measured: $0.047$ from KS$_1$ to KS$_2$), so the largest anti-D3 charge is reached on KS.

\section{KKLT de Sitter vacua}

In KKLT, fluxes and non-perturbative effects stabilize all moduli in a supersymmetric anti-de Sitter vacuum with an exponentially small cosmological constant, which sufficiently redshifted anti-branes uplift to a positive value.
However, in a compactification, a bound of the form \eqref{eq:gsM2bound} limits the achievable redshift.

Specifically, for a single anti-brane, our result requires $g_s M^2 \geq \nu_c^{-1} \approx 93$.
On the other hand, tadpole cancellation bounds the
flux-induced D3 charge by $KM \leq Q$, 
where $K$ is the $H_3$ flux  on the non-compact cycle of the throat and $Q$ is determined by the topology of the compactification. 

The same fluxes 
stabilize the conifold deformation parameter, and hence 
determine
the hierarchy
\begin{equation}\label{eq:hierarchy}
    \log\frac{\Lambda_\mathrm{UV}}{\Lambda_\mathrm{IR}}
    = \frac{2\pi}{3}\frac{KM}{g_s M^2}
    \leq \frac{2\pi}{3} Q\,\nu_c \,.
\end{equation}
For orientifolds with local D7-brane tadpole cancellation, the tadpole is bounded by $Q \leq 252$ \cite{Moritz:2023jdb}, which limits the hierarchy to $\Lambda_\mathrm{UV}/\Lambda_\mathrm{IR} \lesssim 3\cdot 10^{2}$. 
Non-local D7-brane tadpole cancellation \cite{Crino:2022zjk} or F-theory \cite{Klemm:1996ts} allow for larger hierarchies.
However, larger tadpoles come with more moduli, whose stabilization must also be accounted for in the tadpole budget \cite{Bena:2020xrh}.

A stronger constraint comes from the singular bulk problem \cite{Gao:2020xqh}, 
which our result severely aggravates.
For a single 
K\"ahler modulus $T$, matching \eqref{eq:hierarchy} with the non-perturbatively generated AdS scale yields 
$\Re T \lesssim  Q \, \nu_c$,
up to $\mathcal{O}(1)$ factors \cite{Carta:2019rhx}.
This bounds the corresponding divisor volume so that the D3 charge in the throat renders the warp factor negative over large parts of the bulk CY and induces large curvatures.
To retain control over $\alpha'$ corrections, \cite{Gao:2020xqh} estimate $Q \gtrsim g_s^4 M^{10}$, i.e. $Q \gtrsim 7 \cdot 10^{10}$ for our bound and $g_s = 0.1$,
far beyond the largest known tadpole $Q = 75\, 852$ \cite{Klemm:1996ts}.

The problem may be evaded with a sufficiently large number of K\"ahler moduli.
For control \cite{Gao:2020xqh} estimate
\begin{equation}
    h^{1,1} \gtrsim \left(g_s M^2\right)^\frac32 \geq \nu_c^{-\frac32} \approx 895 \,,
\end{equation}
exceeding the largest known $h^{1,1} = 491$ in the Kreuzer-Skarke list \cite{Kreuzer:2000xy}.
For comparison, $g_s M^2 \approx 12$, as used in \cite{Gao:2020xqh}, requires only $h^{1,1} \gtrsim 42$.

These estimates depend on $\mathcal{O}(1)$ factors and empirical scalings, which may leave some room for $g_s M^2 \sim \mathcal{O}(10)$ but likely not for $g_s M^2 \geq \nu_c^{-1}$.
It is therefore instructive to compare with explicit constructions of candidate de Sitter vacua \cite{McAllister:2024lnt, Compagnin:2026pwm}.
The example with the largest $g_s M$ in \cite{Compagnin:2026pwm} has $g_s M \approx 3.45$ and $M=13$, giving $g_s M^2 \approx 45$ at $h^{1,1} = 347$.
This is consistent with the estimate $h^{1,1} \gtrsim (g_s M^2)^{3/2} \approx 300$,
but violates our bound by at least a factor of two.

\section{Conclusions}

By numerically constructing backreacted antibrane solutions, we confirm a bound of the form \eqref{eq:gsM2bound} on their existence.
Combined with the bulk-control estimates of \cite{Carta:2019rhx, Gao:2020xqh}, this bound severely constrains the KKLT construction of de Sitter vacua in string theory 
and renders its realization in weakly coupled type IIB unlikely.

We also find an infinite ladder of regular, non-supersymmetric solutions with KS asymptotics and explain their self-similarity.
Each gives rise to a distinct family of antibrane solutions.
These solutions likely correspond to unstable excited states of the dual gauge theory.
We leave their  
interpretation for future work.

Two caveats remain.
First, for a single antibrane, the bound is saturated at $g_sM=\sqrt{93\,g_s}$ (e.g.\ $g_sM\approx3$ for $g_s=0.1$), at the edge of the supergravity regime, where curvature corrections could shift the numerical coefficient.
In the holographic setting, however, one can approach the bound while keeping $g_s \ll 1$ and $g_s M \gg 1$ by increasing the antibrane number.
For a recent discussion of $\alpha'$ corrections in this context, see \cite{Hebecker:2022zme,Schreyer:2022len,Schreyer:2024pml}.

Second, we work in the smeared approximation.
Anti-D3 branes at the KS tip polarize into NS5-branes \cite{Kachru:2002gs}, opening a decay channel and leading to the independent metastability bound $M \gtrsim 12 N_{\overline{\mathrm{D3}}}$.
This effect may also cure the flux singularity in the IR \cite{Cohen-Maldonado:2015ssa, Armas:2018rsy, Blaback:2019ucp, Nguyen:2021srl}.
A full treatment would require backreacted NS5-brane solutions beyond the cohomogeneity-one PT ansatz \eqref{eq:metricansatz}.

We nevertheless expect the qualitative form of the bound \eqref{eq:gsM2bound} to survive these refinements, since it has a simple energetic interpretation.
The dynamics stabilizing the tip are localized in the IR, so the resulting potential is redshifted along with the antibrane energy.
Any positive tension at the tip favors a shift further towards the IR and, if sufficiently large, can overcome stabilization.
This mechanism is already visible in a Randall-Sundrum compactification \cite{Randall:1999ee} with Goldberger-Wise radion stabilization \cite{Goldberger:1999uk} (see, e.g.,~\cite{Brummer:2005sh, Randall:2019ent, Lust:2025vyz} for recent accounts).
A similar bound for Klebanov-Strassler black holes \cite{Buchel:2018bzp, Bena:2019sxm} supports this interpretation.

\begin{acknowledgments}
I would like to thank Iosif Bena, Emilian Duda\textcommabelow{s}, Mariana Gra\~na, and Michela Petrini for helpful discussions.

The numerical code used in this work was written with the assistance of Claude (Opus 5.5 and Fable 5.2) by Anthropic and is available at \url{https://github.com/sluest/ks-antibranes}.
AI assistants were also used in the preparation of the manuscript.
The author takes full responsibility for the content of this paper.
\end{acknowledgments}

\appendix

\section{One-dimensional action}\label{app:PT}

The dynamics of the eight fields $\phi^a=(x,\,y,\,p,\,A,\,f,\,k,\,F,\,\Phi)$ parametrizing the ansatz in eqs.~\eqref{eq:metricansatz} and \eqref{eq:fluxansatz} is encoded in the one-dimensional action
\begin{equation}\label{eq:PTaction}
    S=-P^4\int d\tau\left[\frac{1}{2}\,G_{ab}(\phi)\,\dot \phi^a\dot \phi^b+V(\phi)\right] \,,
\end{equation}
with $V=\tfrac18\,G^{ab}\,\partial_aW\,\partial_bW$.
In our conventions,
\begin{equation}\label{eq:Gab}
\begin{split}
&G_{ab}\,d\phi^a d\phi^b = e^{4p+4A}\Big[ dx^2+\tfrac12\,dy^2+6\,dp^2-6\,dA^2 \\
&+\tfrac14\,d\Phi^2  +\tfrac14\,e^{-\Phi-2x}\left(e^{-2y}df^2+e^{2y}dk^2\right)+\tfrac12\,e^{\Phi-2x}dF^2\Big] \,,
\end{split}
\end{equation}
while the superpotential is given by
\begin{equation}\label{eq:W}
W=-e^{4A-2p-2x}-e^{4A+4p}\cosh y+\tfrac12\,e^{4A+4p-2x}K \,,
\end{equation}
with $K=f\,(F-2)-k\,F$.
The resulting equations of motion
\begin{equation}\label{eq:eoms}
    \frac{d}{d\tau}\big(G_{ab}\,\dot\phi^b\big)-\tfrac12\,\partial_a G_{bc}\,\dot\phi^b\dot\phi^c- \partial_a V = 0 \,,
\end{equation}
are subject to the Hamiltonian or zero-energy constraint $G_{ab}\,\dot\phi^a\dot\phi^b-2V =0$.
Supersymmetric solutions, such as KS, solve the first-order equations
\begin{equation}\label{eq:firstorder}
    \dot\phi^a=\tfrac12\,G^{ab}\,\partial_b W \,,
\end{equation}
which imply \eqref{eq:eoms} and the zero-energy constraint.

The equations of motion and the constraint have three exact symmetries:
constant translations of the radial coordinate,
\begin{equation}\label{eq:tautranslation}
    \phi^a(\tau) \to \phi^a(\tau - \tilde \tau) \,,
\end{equation}
constant shifts $A \to A + c$, corresponding to a rescaling of the four-dimensional coordinates,
and the scaling symmetry
\begin{equation}\label{eq:scaling}
\begin{gathered}
x\to x+\lambda \,,\quad p\to p-\tfrac{\lambda}{3} \,,\quad A\to A+\tfrac{4\lambda}{3} \,, \\
\Phi\to\Phi+2\lambda \,, \quad f\to e^{2\lambda}f \,,\quad k\to e^{2\lambda}k \,,
\end{gathered}
\end{equation}
with $y$ and $F$ unchanged, under which $G_{ab}$ and $W$ are multiplied by $e^{4\lambda}$.
In ten dimensions, it combines a rescaling of the metric with an $\mathrm{SL}(2,\mathbb{R})$ shift of the dilaton, such that $F_3$ stays invariant.

\section{KT solution and UV boundary conditions}\label{app:KT}

The Klebanov-Tseytlin solution \cite{Klebanov:2000nc} is an exact, supersymmetric solution of \eqref{eq:firstorder} and reads
\begin{equation}\label{eq:KT}
\begin{gathered}
    e^{2A+2p-x}=h^{-1/2}e^{2A_s} \,,\quad
    e^{-6p-x}=\tfrac19\,h^{1/2}e^{2\tau/3} \,,\\
    e^{x}=\tfrac16\,h^{1/2}e^{2\tau/3} \,,\quad
    h=54 \left(\tau-\tau_1+\tfrac34\right)e^{-4\tau/3} \,,\\
    y=0 \,,\quad f=k=-(\tau-\tau_1) \,, \quad F=1,\quad \Phi=0 \,.
\end{gathered}
\end{equation}
It depends on two constants $\tau_1$ and $A_s$.
Under radial translations \eqref{eq:tautranslation} they transform as $\tau_1\to\tau_1+\tilde \tau$ and $A_s\to A_s-\tilde \tau/3$, leaving $A_s+\tau_1/3$ invariant.
$A_s$ is a gauge parameter and may be removed by a rescaling of the four-dimensional coordinates.
We fix it by setting $A_s=-\tau_1/3$, so that the solution depends only on $\tau-\tau_1$.

To obtain the seven normalizable modes in the UV boundary conditions \eqref{eq:KTbc},
we linearize the equations of motion and the zero-energy
constraint around \eqref{eq:KT} and make the ansatz \cite{Berg:2005pd}
\begin{equation}\label{eq:KTmodes}
    \delta\phi^a(\tau)=e^{-\Delta u/3}v^a(u) \,,
    \quad u=\tau-\tau_1+\tfrac34 \,,
\end{equation}
where $v^a(u)=\sum_{j=-1}^{1}v^a_j\,u^j$.

The resulting modes decompose into an even and an odd sector under the symmetry $(y,f,k,F)\to(-y,k,f,2-F)$ of the  KT
solution.
We define $b_\pm=(f\pm k)/2$, $X=x+3p$ and $Z=p+A$.
In the odd sector we then find
\begingroup\small
\begin{equation*}
\begin{array}{c|ccc}
\Delta & v^y & v^{b_-} & v^F \\ \hline
3 & 0 & -1 & 1 \\
3 & 1 & 1-u & u \\
7 & -100 & 60u-87 & 60u+63
\end{array}
\end{equation*}
\endgroup
and in the even sector
\begingroup\small
\begin{equation*}
\setlength{\arraycolsep}{3.8pt}
\begin{array}{@{}c|ccccc@{}}
\Delta & v^x & v^X & v^Z & v^{b_+} & v^\Phi \\ \hline
4 & -3/u & 0 & 0 & 12 & 16 \\
4 & -2-3/u & 4 & 1 & 12u+9 & 8u \\
6 & 30+9/u & 75 & 25 & 0 & 0 \\
8 & 160u-212-53/u & -480 & -80u-174 & 600u & -600
\end{array}
\end{equation*}
\endgroup
where each row gives one mode, with all components in the
other sector vanishing.

\section{IR boundary conditions}\label{app:IR}

\subsection{Regular tip}

A smooth geometry with finite-size $S^3$ and shrinking $S^2$ in the IR requires $e^{x-y}$, $e^{-6p - x}$, and $e^{2A+2p -x}$ to approach finite, positive values and $e^{x+y} \sim \tau^2$ as $\tau \to 0$. 
Concretely, the IR conditions on the metric \eqref{eq:metricansatz} read
\begin{equation}\label{eq:regulartipmetric}
\begin{gathered}
    A=\tfrac23\log\tau+A_0+\mathcal{O}(\tau^2) \,,\qquad x=\log\tau-3p_0+\mathcal{O}(\tau^2)\,, \\
    p=-\tfrac16\log\tau+p_0+\mathcal{O}(\tau^2) \,, \qquad y=\log\tfrac{\tau}{2}+\mathcal{O}(\tau^2) \,,
\end{gathered}
\end{equation}
while regularity of the fluxes and a finite dilaton require
\begin{equation}\label{eq:regulartipfluxes}
\begin{gathered}
    f=f_3\,\tau^3+\mathcal{O}(\tau^5)\,,\qquad k=k_1\,\tau+k_3\,\tau^3 + \mathcal{O}(\tau^5) \,,\\
    F=F_2\,\tau^2+\mathcal{O}(\tau^4) \,,\qquad \Phi=\Phi_0+\mathcal{O}(\tau^2) \,.
\end{gathered}
\end{equation}
This tip ansatz is compatible with the equations of motion, which also fix all higher-order coefficients in terms of seven constants of integration $A_0$, $p_0$, $f_3$, $k_1$, $k_3$, $F_2$ and $\Phi_0$.

\subsection{Smeared anti-branes}

The tip ansatz to describe  the near-brane behavior of (anti-)D3-branes smeared over the $S^3$ reads
\begin{equation}\label{eq:branetipansatz}
\begin{gathered}
    A=\tfrac12\log\tau+A_0+\mathcal{O}(\tau) \,,\qquad x=\tfrac12\log(|n|\,\tau)+\mathcal{O}(\tau)\,,\\
    p=-\tfrac16\log|n|+p_1\,\tau+\mathcal{O}(\tau^2) \,,\\
    y=\log\tfrac{\tau}{2}+y_1 \tau + y_2 \tau^2 + \mathcal{O}(\tau^3) \,,
\end{gathered}
\end{equation}
such that the warp factor diverges as $e^{-4A - 4p + 2 x} \sim 1 / \tau$ for $\tau \to 0$.
The fluxes and the dilaton become
\begin{equation}\label{eq:antibraneIRfluxes}
\begin{gathered}
    f=-\frac{n}{2}+f_2\,\tau^2+\mathcal{O}(\tau^3)\,,\qquad k=k_0+k_1\,\tau+\mathcal{O}(\tau^2) \,,\\
    F=\mathcal{O}(\tau) \,,\qquad \Phi=\Phi_0+\mathcal{O}(\tau) \,.
\end{gathered}
\end{equation}
As for the regular tip, the equations of motion fix all higher-order terms, including $y_1$, in terms of seven constants of integration $A_0$, $p_1$, $y_2$, $f_2$, $k_0$, $k_1$, and $\Phi_0$.

\subsection{Singular tip}

The leading IR behavior of the singular solutions at the center of 
each anti-D3 spiral reads
\begin{equation}\label{eq:singulartip}
\begin{gathered}
    A=\tfrac35\log\tau+A_0+\mathcal{O}(\tau^{6/5}) \,,\quad p=-\tfrac16\log|n|+\mathcal{O}(\tau^{6/5}) \,, \\
    x=\tfrac12\log\Big(\tfrac{5}{\sqrt{42}}\,|n|\,\tau\Big)+\mathcal{O}(\tau^{6/5})\,,\\
  y=\log\Big(\tfrac{5}{\sqrt{42}}\,\tfrac{\tau}{2}\Big)+\mathcal{O}(\tau^{6/5}) \,,
\end{gathered}
\end{equation}
such that the warp factor diverges as $e^{-4A-4p+2x}\sim\tau^{-7/5}$ for $\tau\to0$.
The fluxes and the dilaton become
\begin{equation}\label{eq:singulartipfluxes}
\begin{gathered}
    f=-\frac{n}{2}+ \mathcal{O}(\tau^{7/5})\,,\qquad k=k_0+\mathcal{O}(\tau^{6/5}) \,,\\
    F= \mathcal{O}(\tau^{6/5}) \,,\qquad \Phi=-\tfrac15\log\tau+\Phi_0+\mathcal{O}(\tau^{6/5}) \,.
\end{gathered}
\end{equation}
In contrast to the other two tips, at given $n$ this ansatz depends only on six free constants of integration.
As a consequence, solutions with a singular tip exist only at isolated values of $n$.

\section{Spectrum and Energy}
\label{app:spectrum}

\subsection{Spin-0 spectrum}

Following \cite{Berg:2005pd,Berg:2006xy}, we numerically compute the masses $m$ of the scalar fluctuations around our solutions within the ansatz in eqs.~\eqref{eq:metricansatz}, \eqref{eq:fluxansatz}.
For all solutions, we quote $m^2$ in units of $(g_s M\alpha')^{-1} e^{2A_\mathrm{KS}+2p_\mathrm{KS}-x_\mathrm{KS}}\big|_{\tau=0}$, i.e.\ relative to the IR warp factor of the KS solution with the same UV data.
Table~\ref{tab:spectrum} lists examples for different branches of solutions.

\begin{table}[htb]
\begin{ruledtabular}
\begin{tabular}{lc|ccccc}
 & $\nu/\nu_c$ & \multicolumn{5}{c}{$m^2$} \\ \hline
KS                              & 0      & 0.79     & 1.84    & 3.59 & 5.52 & 7.01 \\
$\mathrm{KS}^{(1)}$             & 0.10   & 0.78     & 1.81    & 3.54 & 5.41 & 6.92 \\
$\mathrm{KS}^{(1)}$             & 0.9999 & 0.24     & 0.67    & 1.86 & 3.14 & 5.10 \\
$\mathrm{KS}^{(2)}$             & 0.9998 & $-0.37$  & 0.67    & 1.78 & 3.13 & 4.97 \\
\hline
$\mathrm{KS}_1$                 & 0      & $-1.05$  & 0.32    & 1.45 & 1.77 & 2.80 \\
$\mathrm{KS}_1^{(1)}$           & 0.60   & $-1.02$  & 0.28    & 1.45 & 1.64 & 2.76 \\
\hline
$\mathrm{KS}_2$                 & 0      & $-1.43$  & $-0.70$ & 0.23 & 1.24 & 1.42
\end{tabular}
\end{ruledtabular}
\caption{\label{tab:spectrum}
Lightest five scalar masses in the units defined above.
$\mathrm{KS}_k^{(b)}$ denotes the anti-brane solutions on the $b$-th branch of the family that starts at $\mathrm{KS}_k$.
For each family, $\nu_c$ denotes its maximal anti-brane charge.}
\end{table}

\subsection{Overlap between the modes}

In the gauge $\delta A = 0$ (cf.~\cite{Berg:2005pd}), all modes $\delta\phi^a$ of a given solution are orthonormal with respect to
\begin{equation}
    \langle \delta\phi, \delta\phi' \rangle = \int_0^T d\tau  \, e^{-2A-8p}\, G_{ab}\, \delta\phi^a\, \delta\phi'^b \,,
\end{equation}
with $G_{ab}$ given in eq.~\eqref{eq:Gab}.
We compute the overlap between the modes of two solutions with this inner product, where $e^{-2A-8p} \, G_{ab}$ is evaluated on either solution.
Table~\ref{tab:overlap} illustrates this for two antibrane solutions.

\begin{table}[htb]
\begin{ruledtabular}
\begin{tabular}{c|ccccc}
$\nu/\nu_c = 0.10$ & \multicolumn{5}{c}{$\nu/\nu_c = 0.9999$} \\
$m^2$ & 0.24 & 0.67 & 1.86 & 3.14 & 5.10 \\ \hline
0.78 & 0.15 & 0.98 & 0.12 & 0.08 & 0.05 \\
1.81 & 0.43 & 0.18 & 0.87 & 0.03 & 0.13 \\
3.54 & 0.14 & 0.06 & 0.11 & 0.97 & 0.05 \\
5.41 & 0.33 & 0.04 & 0.30 & 0.13 & 0.86 \\
6.92 & 0.01 & 0.07 & 0.00 & 0.10 & 0.07 \\ \hline
sum of squares & 0.33 & 0.99 & 0.88 & 0.98 & 0.76
\end{tabular}
\end{ruledtabular}
\caption{\label{tab:overlap}
Overlaps $\left|\langle \delta\phi, \delta\phi' \rangle\right|$ between the five lightest modes on $\mathrm{KS}^{(1)}$ at $\nu/\nu_c = 0.10$  and at $\nu/\nu_c = 0.9999$, evaluated on the former.
The last row indicates the fraction of each mode at $\nu/\nu_c = 0.9999$ that is spanned by the five modes at $\nu/\nu_c = 0.10$.}
\end{table}

\newpage
\subsection{Energy}

\begin{figure}[h]
    \centering
    \includegraphics[width=0.9\linewidth]{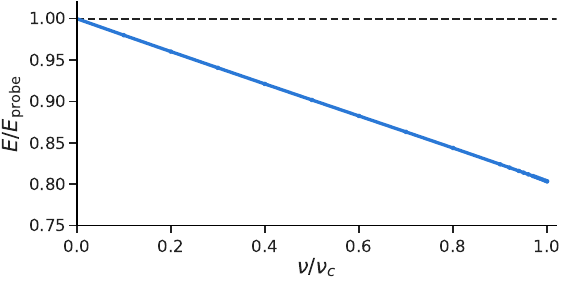}
    \caption{Energy of the anti-brane solutions (on $\mathrm{KS}^{(1)}$) relative to the energy of probe anti-branes at the tip of KS.}
    \label{fig:energy}
\end{figure}

We define the energy of a solution per unit four-dimensional coordinate volume as
\begin{equation}
    E = \frac{P^4}{2} \int_0^T d\tau\, G_{ab} \Big(\dot\phi^a - \tfrac12 G^{ac}\partial_c W\Big)\Big(\dot\phi^b - \tfrac12 G^{bd}\partial_d W\Big) \,,
\end{equation}
i.e. $E = - S - \tfrac{P^4}{2} W\big|_0^T$, with $S$ the on-shell value of the action \eqref{eq:PTaction}.
It vanishes for supersymmetric solutions, such as KS, and we evaluate it for all solutions at the same UV data.
We compare it with the energy of $|N_\mathrm{D3}|$ probe anti-branes at the tip of KS,
\begin{equation}
    E_\mathrm{probe} = \left. 2\pi P^4 \, \nu\, e^{4A_\mathrm{KS}+4p_\mathrm{KS}-2 x_\mathrm{KS}}\right|_{\tau=0} \,.
\end{equation}
Fig.~\ref{fig:energy} shows their ratio along $\mathrm{KS}^{(1)}$, which decreases approximately linearly from $1$ at $\nu = 0$ to $0.80$ at $\nu_c$.

\vfill

\bibliography{main}

\end{document}